\documentclass[aps,singlecolumn,pra,showpacs,amsmath,amssymb,longbibliography,showkeys,10pt]{revtex4-2}
\usepackage{graphicx}
\usepackage{epstopdf}
\usepackage[normalem]{ulem}
\usepackage{braket}
\usepackage{amsmath}
\usepackage{hyperref}
\usepackage[dvipsnames]{xcolor}
\usepackage{ulem}
\allowdisplaybreaks

\begin{document}

\title{Metastable-state lifetimes in Jaynes--Cummings amplitude bistability}

\author{Th. K. Mavrogordatos}
\email{themis.mavrogordatos@fysik.su.se}
 \affiliation{Department of Physics, AlbaNova University Center, SE 106 91, Stockholm, Sweden}

\date{\today}

\begin{abstract}
We operationally determine the lifetime of the highly excited metastable state in quantum amplitude bistability on the boundary of the first-order dissipative quantum phase transition breaking down the Jaynes--Cummings photon blockade. Spontaneously generated coherent-state superpositions are regarded as ``independent trials'' to precipitate a macroscopic downward switch, associated with rare events where the conditioned photon emission rate from the cavity increases. The corresponding ``success probability'' is produced by a null measurement record involving a short-lived bound state pair formed by conditioned metastable and unstable states. We thus reveal the fundamental role of the unstable state in determining the stochastic metastable state duration along with its scaling with the system size, which is otherwise inaccessible from the methods treating ensemble averages. 
\end{abstract}


\maketitle

\section{Introduction}
 
Despite several endeavours to assess the lifetime of metastable states in a variety of contexts~\cite{dykman1988quantum, Shteto1999, Tretiakov2003, Dykman2012, Xiang2026}, the corresponding operational consequences of continuous monitoring the bistable switching output of an open quantum system have not been addressed to date. A unique perspective to this problem is offered by the scaling of quantum fluctuations in the regime where Jaynes--Cummings (JC) bistability manifests itself: a strong-coupling ``thermodynamic limit'' sends the the system size parameter $n_{\rm scale}$ to infinity together with the light-matter coupling strength~\cite{CarmichaelBook2, Carmichael2015}. In this limit, a pronounced disparity between quantum dynamics and the mean-field response marks the manifestation of criticality in the persistence of photon blockade for the JC oscillator driven out of equilibrium~\cite{StrongCoupling2019}.

To analyze the switching dynamics, the prevalent focus has been placed on the spectral theory of the Liouvillian super-operators~\cite{Minganti2018} dictating the evolution of ensemble averages towards a unique nonequilibrium steady state~\cite{Nigro2019} exhibiting criticality~\cite{Curtis2021}, while critical slowing down of the averaged open system response for observables and correlations arises as the key universal effect owing to the very onset of bistability~\cite{CarmichaelBook1, Carr2013, Carmichael2015, Fink2018, Brookes2021}. In the first prediction of single-atom bistability about four decades ago, a slow-switching (the lowest nonzero) eigenvalue of the Liouvillian was shown to govern the exchange of probability~\cite{Savage1988}. Alternatively, the concept of quantum activation~\cite{dykman1988quantum, Dykman2012} has been linked to the escape from an attractor along a particular most probable path in phase space towards a saddle point, due to the presence of diffusion over quasi-energy levels; the latter is due to quantum fluctuations and persists even at zero temperature. 

In our treatment we retain the concept of a trajectory involving an unstable state in the phase-space picture of the dynamical evolution, but take a markedly different approach to underpin the special character of the strong-coupling limit: we focus on what actually makes a photon scattering record in amplitude bistability, via a tomography of the conditioned field distribution from the initial generation to the end of a highly excited metastable state. Crucially, we appropriately incorporate the timescale of the downward switch --- calculated via a coherent process revealed by the theory of quantum trajectories --- to the lifetime of the entire metastable state in the context of ``success probability'' of realizing the switch.

On the experimental front, following the demonstration of the photon-blockde breakdown via a first-order dissipative quantum phase transition (QPT) in circuit QED~\cite{Fink2017}, the stabilization of attrators with average metastable-state lifetimes in the range of hunders to thousands of (intra)cavity lifetimes was reported in Ref.~\cite{Sett2024}. A finite-size scaling relation was proposed to fit the experimental data, with $n_{\rm scale}$ raised to a suitable power, following the overall increase of bright-state lifetimes with the light-matter coupling strength, reported in~\cite{Vukics2019} on the basis of quantum trajectory simulations. 

In this brief report, we reappraise the relevance of a simple exponential scaling law of the kind, and analyze the switching dynamics through quantum trajectories generated via an exemplary method of record making which is suggested by the very form of a Lindblad master equation ---direct photodetection. In such unraveling, a downward switch as a macroscopic event is conditioned on the appearance of the unstable state, which has a significantly shorter lifetime than that of the metastable states, typically a small fraction of the cavity lifetime. Section~\ref{sec:model} introduces the equation governing ensemble averages in JC bistability as well as the algorithm to generate single realization corresponding to the photon scattering experiments. The notion of upward jumps is introduced, used to operationally define the three main components of the high-excitation metastable state in Sec.~\ref{sec:const}. The mapping of a downward switch to the localization process of coherent states in an empty cavity is discussed in Sec.~\ref{sec:PSc}, before reaching Sec.~\ref{sec:Poisson}, where the pieces detailed in the previous sections are put together towards a statistical interpretation of the metastable state lifetimes according to the Poisson limit theorem. A short concluding section, touching on the distinction between {\it a priori} and {\it a posteriori} estimates of the state lifetimes and the corresponding switching rate, as well as on the consequences of the detailed balance breakdown, closes the paper out. 

\section{Bistability master equation and its direct-photodetection unraveling}
\label{sec:model}

We start with the Lindblad master equation (ME) for the density matrix $\rho$ of our reduced system, which describes a single driven damped cavity mode of the quantized electromagnetic field interacting with a two-state `atom'. In a frame rotating with the drive, we write~\cite{Carmichael1993QTI, Carmichael2015}
\begin{equation}\label{eq:MEJC}
\frac{d\rho}{dt}=\frac{1}{i\hbar}[H_{\rm JC}, \rho] + \kappa (2a\rho a^{\dagger}-a^{\dagger}a\rho-\rho a^{\dagger}a),
\end{equation}
with
\begin{equation}
H_{\rm JC}=-\hbar \Delta \omega(a^{\dagger}a + \sigma_{+}\sigma_{-})+i\hbar g (a^{\dagger}\sigma_{-}-a\sigma_{+}) + i\hbar \varepsilon(a^{\dagger} - a)
\end{equation}
the familiar JC Hamiltonian where the mode and the `atom' share the same resonance frequency $\omega_0$. In the above expression, $a$ and $a^{+\dagger}$ annihilation and creation operators for the cavity field, $\sigma_{+}$,  $\sigma_{-}$ are the Pauli spin operators for raising and lowering the `atomic' state, and $g$ is the dipole coupling constant with $g=\sqrt{\mu^2 \omega_0/(2\hbar \epsilon_0 V)}$, where $\mu$ is the transition dipole moment, and $V$ is the cavity mode volume. The cavity mode is coherently driven by an external field with amplitude $\varepsilon$ and frequency $\omega_D$, detuned from the cavity resonance frequency by an amount $\Delta \omega=\omega_D-\omega_0$.
  
A {\it quasi}probability distribution of the cavity state~\cite{CarmichaelBook1} can be obtained from the cavity density matrix $\rho_c=\langle + |\rho| + \rangle  +\langle - |\rho| - \rangle$, where $|+\rangle$ and $|-\rangle$ the upper and lower `atomic' states. We can then define~\cite{Alsing1991, CarmichaelBook1}
\begin{equation}
Q(x+iy)=e^{-(x^2+y^2)}\sum_{n,m}\frac{(x-iy)^n (x+iy)^m}{\sqrt{m!n!}} \langle n | \rho_{\rm cav} |m \rangle,
\end{equation}
where $|n\rangle$ ($n=0,1,2,\ldots$) are Fock states of the cavity field; $\rho_{\rm cav}$ as a function of time can be a either an unconditional or a conditioned state, in the former sense dictated by the solution of the ME~\eqref{eq:MEJC}. In the limit $t\to \infty$, we may thus generate the steady-state distribution $Q_{\rm ss}(x+iy)$. This unconditional quantity is used to demark the boundary of a first-order QPT in Fig. 2(a) of~\cite{Carmichael2015}.

To generate single realizations modeling a photon scattering experiment where bistable switching occurs, we need to detail a consistent method for the generation of the conditioned states $\rho_{\rm cav} (t)$ based on the continuous monitoring of the output field; this is accomplished by the theory of quantum trajectories~\cite{Tian1992, Carmichael1993QTII, Carmichael1993QTIV, Carmichael1999, Reiner2001}. Under direct photodetection, the un-normalized record (REC) wavefunction $|\overline{\psi}_{\rm REC}(t)\rangle$ in a single realization satisfies a Schr\"{o}dinger equation 
\begin{equation}\label{eq:MC1}
\tilde{H}|\overline{\psi}_{\rm REC}(t)\rangle=i\hbar \frac{d}{dt}|\overline{\psi}_{\rm REC}(t)\rangle,
\end{equation}
where $dt$ is approximated by a time step $\Delta t$ (with $\omega_0^{-1}\ll \Delta t \ll  \kappa^{-1}$)  in the numerical implementation --- a quantum Monte Carlo algorithm~\cite{CarmichaelBook2}. In Eq.~\eqref{eq:MC1}, the non-Hermitian Hamiltonian
\begin{equation}\label{eq:MC2}
\tilde{H}=H_{\rm JC}- i\hbar \kappa a^{\dagger}a=-\hbar \Delta \omega(a^{\dagger}a + \sigma_{+}\sigma_{-})+i\hbar g (a^{\dagger}\sigma_{-}-a\sigma_{+}) + i\hbar \varepsilon(a^{\dagger} - a)- i\hbar \kappa a^{\dagger}a,
\end{equation}
generates a continuous evolution with decay probability $2\kappa\langle \psi_{\rm REC}(t)| a^{\dagger}a |\psi_{\rm REC}(t)\rangle \, \Delta t$ [where $|\psi_{\rm REC}(t)\rangle$ is the normalized record state function] through the photon loss channel~\footnote{Equation~\eqref{eq:MC2} is solved via a 4$^{\rm th}$-order Runge-Kutta method, and the state function is expanded in a Fock-state basis $|n\rangle$ with $50-55$ levels, sufficient to ensure convergence for the values of $n_{\rm scale}$ used here. The initial state is always set to the ground, $|n=0\rangle\,|-\rangle$, while the time step has $\kappa \Delta t \sim 10^{-3}$.}.  If the probability for this channel is less than a random number uniformly distributed between $0$ and $1$ then the continuous evolution proceeds. If however this probability is greater than the said number at a particular time $t=t_j$, then, in the simulated photon scattering experiment a photoelectron ``click'' is recorded by the detectors in the far field and the record (REC) wavefunction collapses to
\begin{equation}\label{eq:MC3}
|\psi_{\rm REC}(t_j)\rangle \equiv \frac{a |\psi_{\rm REC}(t_{j-})\rangle}{\langle \psi_{\rm REC}(t_{j-})| a^{\dagger}a |\psi_{\rm REC}(t_{j-})\rangle},
\end{equation}
where $t_{j-}$ is the time immediately prior to the jump at $t_j$. 
\begin{figure*}
\includegraphics[width=0.99\textwidth]{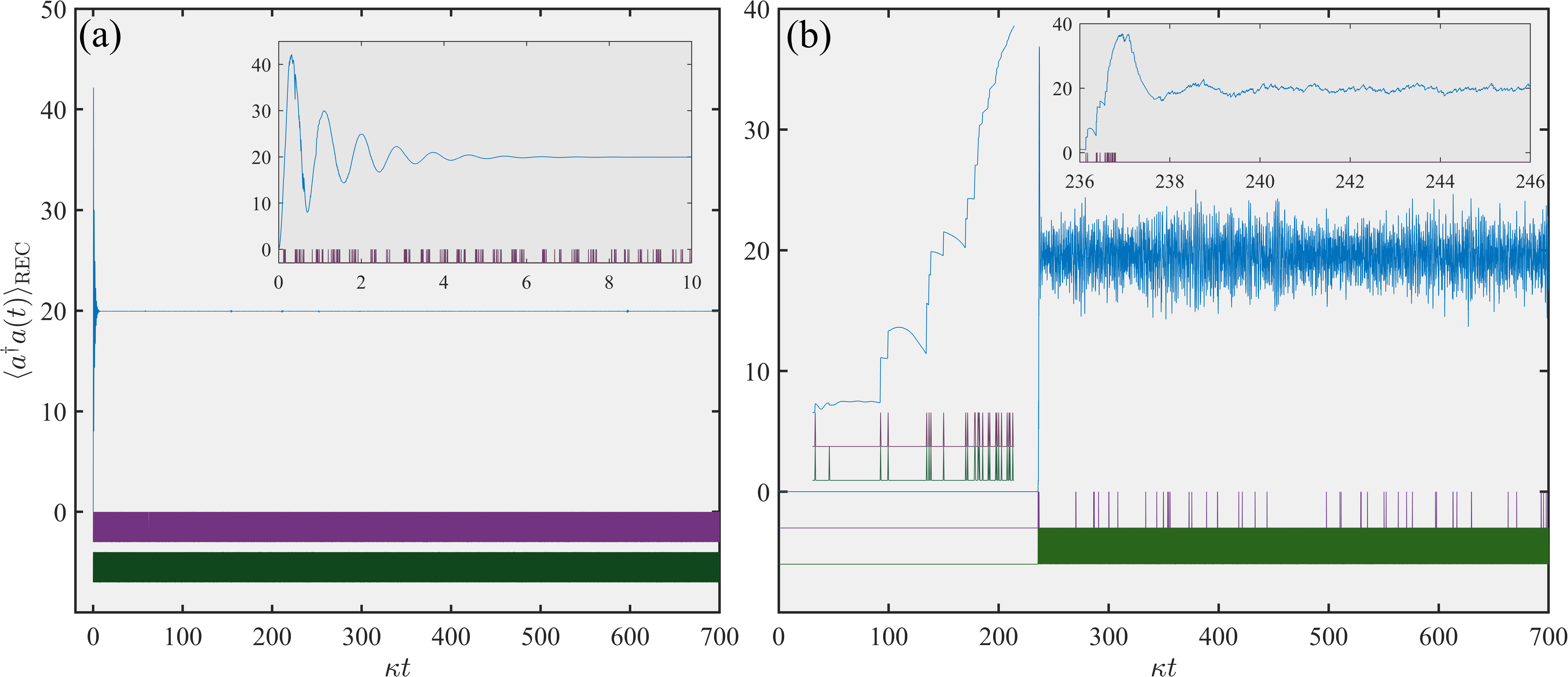}
\caption{{\it Dearth of upward jumps in quantum amplitude bistability}. Sample quantum trajectories of the conditioned photon number $\langle a^{\dagger}a(t) \rangle_{\rm REC}$ against $700$ cavity lifetimes for $g/\kappa=0$, $\varepsilon/\kappa=36$ in {\bf (a)}, and $g/\kappa=50$, $\varepsilon/\kappa=11.55$ in {\bf (b)}. The upper series of strokes in both indicates the upwards jumps, while the bottom series corresponds to the total cavity emissions. The two labeled insets focus on the first $10$ cavity lifetimes depicting the underdamped oscillations of the empty-cavity steady-state in (a), and the transition from the B1 to B2 part of the bright JC metastable state in (b). The unlabeled inset in (b) focuses on the single cavity lifetime $235.8\leq \kappa t \leq 236.8$ during which the bright-state peak is conditioned by $25$ bunched upward jumps.  The upper series of strokes underneath each trajectory marks the upward jumps, while the lower mark the cavity photon emissions. In both plots, $\Delta \omega/\kappa=-8$.}
\label{fig:FIG1}
\end{figure*}
If the conditioned photon number $\langle \psi_{\rm REC}(t_j)| a^{\dagger}a |\psi_{\rm REC}(t_j)\rangle$ increases after the collapse, with 
\begin{equation}
\langle \psi_{\rm REC}(t_j)| a^{\dagger}a |\psi_{\rm REC}(t_j)\rangle > \langle \psi_{\rm REC}(t_{j-})| a^{\dagger}a |\psi_{\rm REC}(t_{j-})\rangle,
\end{equation}
then we speak of an {\it upward} jump (in contrast to a {\it downward} jump where the conditioned photon number decreases). When a photoelectron ``click'' associated with an upward jump is registered, the updated emission probability increases in anticipation of another imminent collapse~\cite{Carmichael1993QTII}. In the next section we will find that, in contrast to what is observed for a coherent or a thermal state of light, a notably bunched sequence of upward jumps is warranted to condition a highly excited macroscopic state in quantum amplitude bistability.  

In the steady state, the mean-field intracavity photon number $|\tilde{\alpha}|^2$ satisfies the following {\it neoclassical} nonlinear equation: 
\begin{equation}\label{eq:neocl}
\frac{|\tilde{\alpha}|^2}{n_{\rm scale}}= \left(\frac{2\varepsilon}{g}\right)^2 \left[1+\left(\frac{\Delta\omega}{\kappa} -\frac{1}{\sqrt{(\Delta\omega\, \kappa/g^2)^2 + |\tilde{\alpha}|^2/n_{\rm scale}}}\right)^2\right]^{-1},
\end{equation}
where $n_{\rm scale}\equiv [g/(2\kappa)]^2$ is the system-size scale parameter~\cite{Carmichael2015, Vukics2019}. In the regions of the drive space $(\Delta\omega/\kappa, \varepsilon/\kappa)$ we are concerned with, Eq.~\eqref{eq:neocl} has three solutions, the highest $|\tilde{\alpha}_1|^2$ corresponding to the {\it bright} (B) state, the lowest $|\tilde{\alpha}_3|^2$ to the {\it dim} (D) state, and the intermediate $|\tilde{\alpha}_2|^2$ to the {\it unstable} (U) state (with $|\tilde{\alpha}_3|^2<|\tilde{\alpha}_2|^2<|\tilde{\alpha}_1|^2$). 

Throughout our discussion, we focus on the strong-coupling regime of JC amplitude bistability with  
\begin{equation}\label{eq:hsc}
\frac{g}{\kappa} \gg 1, \quad \left(\frac{\Delta \omega}{\kappa}\right)^2 \gg 1, \quad \frac{\varepsilon}{\Delta \omega} \sim 1,
\end{equation}
where $(|\tilde{\alpha}|^2/n_{\rm scale}) \ll 1$; our main conclusions in Sec~\ref{sec:Poisson} are nevertheless independent of the above hierarchy of scales, so long as quantum amplitude bistability occurs. In the quantum picture, the B and D states feature as equal-weight peaks in $Q_{\rm ss}(x+iy)$ in the ensemble-average sense (see Fig. 2 of Ref.~\cite{Carmichael2015}), or as metastable states with an equal average lifetime in individual realizations~\cite{Sett2024}. The latter form a telegraph-signal~\cite{Dombi2015} in the course of single realizations spanning a very large number of cavity lifetimes. The U state, on the other hand, is characteristically short-lived in comparison to the B and D states, and appears as a conditioned peaked distribution in phase space only in the course of individual quantum trajectories.

In unraveling the ME~\eqref{eq:MEJC} to quantitatively formulate our statistical method, the three states are assumed to be coherent states and are assigned the conditioned amplitudes $\alpha_1, \alpha_2, \alpha_3$ (without the tilde sign on top), which are to be determined from single realizations. Specifically, the bright state is set to have a fixed amplitude $\alpha_1$ coinciding with the radius of the high-excitation peak of $Q_{\rm ss}(x+iy)$ in phase space~\cite{Carmichael2015} or, alternatively, with the square root of $\overline{n_1(t)}$ --- the time average of the conditioned photon number $n_1(t)\equiv\langle\psi_{\rm REC}(t)|a^{\dagger}a|\psi_{\rm REC}(t)\rangle_{\rm B2}$ over part B2 of the bright state. Before we delve into the particulars of the method, however, let us define of the main parts of the metastable state in question doing away with the above assumptions for the moment.

\section{Constituents of the bright state} 
\label{sec:const}

Every bright-state occurrence of several cavity lifetimes in $\langle\psi_{\rm REC}(t)|a^{\dagger}a|\psi_{\rm REC}(t)\rangle$, which is an individual photon-number realization on the basis of Eqs.~\eqref{eq:MC1}---\eqref{eq:MC3}, comprises three principal parts: {\bf (B1)} an underdamped oscillation with a pronounced overshoot, lasting for a few multiples of $1/\Delta\omega$; {\bf (B2)} a part where a single amplitude squeezed state with an average amplitude $\alpha_1$ fluctuates in time with a standard deviation from the mean $|\alpha_1|^2$ which is smaller than $|\alpha_1|$ --- a sub-Poissonian distribution~\cite{Mandel1982, CarmichaelBook1}. In that part crucially there are occasional appearances of the unstable state with amplitude(s) $\alpha_2$, correlated with upward jumps---what we will subsequently treat as rare events. We may also find scarce localization instances involving pairs of bright and unstable states which nevertheless end up in the bright state; {\bf (B3)} the final localization instance after which the cavity remains in the unstable state for a about a photon lifetime, before reaching the dim state and remaining there for a good number of cavity lifetimes. The boundaries between the three parts are effectively set by upward jumps, with part B2 assumed so long as to include the vast majority of them and effectively exhaust the bright-state lifetime; we also allow for an arbitrariness of several cavity lifetimes ($\sim \kappa^{-1}$) in defining its separation from parts B1 and B3 where there are no upward jumps. Evidently, the distinction between parts B2 and B3 is rather formal, since the duration of the latter is infinitesimal in comparison to that of the former (which also far exceeds the duration $\sim 1/\Delta\omega$ of the B1 part).   

Part B1 is conditioned on a highly bunched photon emission series, where upward jumps interrupt a Rabi oscillation associated with the occupation of the successive JC ladder doublet states. The frequencies of the latter oscillations are given by $2 g \sqrt{n}$~\cite{Fink2008, Bishop2009} where $n$ is the photon excitation of the cavity at a particular time instant. Since the underdamped oscillation reaches its maximum at $\pi/\Delta \omega$~\footnote{We take $\Delta \omega>0$ for convenience instead of writing $|\Delta \omega|$ in all formulas involving the detuning.}, assuming that the Rabi oscillations are interrupted by jumps at half cycle (where the photon emission probability is larger) we can write
\begin{equation}\label{eq:sumF}
\frac{\pi}{2 g} \sum_{n=1}^{n_{\rm max}} \frac{1}{\sqrt{n}}\approx \frac{\pi}{\Delta \omega},
\end{equation} 
where $n_{\rm max}$ is the peak in a photon-number trajectory; its exact value is of course conditioned on the particular series of upward jumps as the JC excitation spiral in phase space is traced through. An example of this series is given in the unlabeled inset of Fig.~\ref{fig:FIG1}(b), where $25$ upward jumps interrupt Rabi oscillations with increasing frequencies; all but one of the total photon emissions in that particular cavity lifetime are actually upward jumps. 

Approximating the sum of Eq.~\eqref{eq:sumF} by $2\sqrt{n_{\rm max}}$ for $n_{\rm max} \gg 1$, we arrive at the simple estimate $n_{\rm max}=(g/\Delta \omega)^2$; the latter is also an upper bound of the upward jumps necessary to initiate the bright state. We note that this result does not depend on $\varepsilon$, which is particular to the boundary of a first-order QPT, with an equal participation of the metastable states, and under the hierarchy~\eqref{eq:hsc}. Moreover, when considering $n_{\rm scale}\to \infty$ the scaled cavity decay rate $\kappa/g \to 0$ and the B2 part excitation tends to half of the peak value $n_{\rm max}$, as expected from an underdamped system response in the limit of zero damping. Whence we can take (for $n_{\rm max} \gg 1$)
\begin{equation}\label{eq:alphaund}
|\alpha_1|^2 \approx \tfrac{1}{2}(g/\Delta \omega)^2,
\end{equation}
which matches Eq. (7) of Ref.~\cite{Vukics2019}, derived by canceling the nonlinear detuning to restore a linear oscillator response from the JC spectrum. When setting $g=0$ (empty cavity), the drive amplitude required to produce a coherent state with mean photon number equal to $|\alpha_1|^2$ is $\varepsilon_{\rm empty}\approx |\alpha_1| \Delta\omega=g/\sqrt{2}$; the photon number trajectory then attains peak values of about $n_{\rm max}$.

In Fig.~\ref{fig:FIG1}, we compare the bright-state formation and evolution, to the transient and steady state of an empty-cavity response ($g=0$) producing a peak position in $Q_{\rm ss}$ with a radius corresponding to the former bright state, {\it i.e.} the drive amplitude is selected so as to satisfy $|\alpha_1|^2=\varepsilon_{\rm empty}^2/(\Delta\omega^2 + \kappa^2) \approx (\varepsilon_{\rm empty}/\Delta\omega)^2$, since the operating regime of bistability has $(\Delta \omega/\kappa)^2 \gg 1$. The steady-state photon number of the trajectory shown in frame (a) is actually very close to $n_{\rm max}/2$ and equally close to the B2 part photon-number average in frame (b). Of course, the evolution from part B1 to part B2 in what makes the ``transient'' does not follow the transient of a second-order linear system response, due to the pronounced JC nonlinearity even at a mean-field level; a linear system, after all, does not exhibit bistability. Nonetheless, the hierarchy~\eqref{eq:hsc} allows for a perturbative expansion with $[\Delta\omega^2/(4 g^2|\tilde{\alpha}|^2)] \ll 1$: taking $\kappa/g \to 0$ in Eq.~\eqref{eq:neocl} while taking $|\tilde{\alpha}|^2/n_{\rm scale}$ very small yet finite, yields $|\tilde{\alpha}|^2\approx \varepsilon^2/[(1-\sqrt{2}/2)^2\Delta\omega^2]$. The neoclassical estimate for the drive amplitude on the boundary of the QPT is provided by equating $|\tilde{\alpha}|^2$ with its value from Eq~\eqref{eq:alphaund}, whence we obtain $\varepsilon=g(1-1/\sqrt{2})/\sqrt{2}$. The intracavity excitation thus obtained for the specific excitation of Eq.~\eqref{eq:alphaund} is then equal to that of an empty cavity with the same detuning $\Delta \omega$ and drive amplitude $\varepsilon_{\rm empty}=g/\sqrt{2}$. Therefore, in the ``thermodynamic limit'' we expect the mean-field JC nonlinearity to reduce, to leading order, to the linear empty-cavity response (with a rescaled drive) with regard to the ratio $\overline{n_1(t)}/n_{\rm max}$. Certainly quantum fluctuations will distort this correspondence, as we can already observe in the trajectories of Fig.~\ref{fig:FIG1} and the actual values of $\varepsilon$ in the ME~\eqref{eq:MEJC} generating an equal-weight superposition of B and D states in Fig.~\ref{fig:FIG2}.

Regarding further differences between the two photon scattering records, we note that the ratio of upward jumps to the total number of photoelectron ``clicks'' during a long interval taken as $255\leq \kappa T_1\leq 700$ in the trajectory of Fig.~\ref{fig:FIG1}(a) is about $0.45$. For part B2 of the bright state depicted in Fig.~\ref{fig:FIG1}(b), this ratio drops to $0.005$ during the same interval --- two orders of magnitude lower. At the same time, the number of total cavity emissions $2\kappa |\alpha_1|^2 T_1$ along the trajectory in (a) remains virtually the same. The dearth of upward jumps is immediately seen from the very first cavity lifetimes of the bright-state formation; following a series of $25$ bunched emissions ($< n_{\rm max}=40$) corresponding to upward jumps, required to condition the generation of the metastable state itself, there are no more for the remaining nine cavity lifetimes.

Continuous monitoring of the cavity output conditions a bound pair of the bright and unstable states with correlation time $\Delta t_{\rm loc} \ll \kappa^{-1}$. In the absence of interruption from photoelectron ``clicks'', the downward switch is completed within a lower time bound approximated by the expression~\cite{JumpsBist}
\begin{equation}\label{eq:Dtloc}
\kappa \Delta t_{\rm loc} = -\frac{\ln\left(\displaystyle\frac{|{\alpha}_2^{\prime}|}{|{\alpha}_1^{\prime}|^2-|{\alpha}_2^{\prime}|(|{\alpha}_2^{\prime}|-1)}\right)}{|{\alpha}_1^{\prime}|^2-|{\alpha}_2^{\prime}|^2},
\end{equation} 
where $\alpha_1^{\prime}$, $\alpha_2^{\prime}$ are the conditional bright and unstable-state amplitudes, respectively, identified midway through the downward switch via conditioned cavity-field distributions. The short `correlation time' of the bound-state pair, bound from above by the formal limit $\kappa \Delta t_{\rm loc, max}=|\alpha_1^{\prime}|^{-1}$ as $|\alpha_1^{\prime}| \to |\alpha_2^{\prime}|$, forms the natural time step to operationally assess the bright state duration; this timescale becomes relevant at every rare event when the unstable state is resolved during the quantum trajectory.  

The tree parts described above can be discerned in the bright states occurring in the course of the quantum trajectories depicted in Fig.~\ref{fig:FIG2} for three different values of $n_{\rm scale}$, ranging from $156.25$ in frame (a) to $625$ in frames (b, d, e) and $900$ in (c). An obvious increase is noted in the bright-state lifetimes when we transition from $n_{\rm scale}=156.25$ to $625$, accompanied by a reduction in the relative weight of upward jumps against the total number of photoelectron ``clicks'' from the detectors intercepting the output field. Before we work out the translation of the above system size parameters into the conditioned quantum fluctuations of amplitude JC bistability, let us look first at how coherent-state superpositions decay to produce photon scattering records from a resonant mode in an empty cavity --- arguably the simplest example of an open quantum system. 

\section{Null measurement record from a damped coherent-state superposition}
\label{sec:PSc}

We will now appeal to a key analytical prediction of quantum-trajectory theory for the decay of a coherent-state superposition in an undriven empty cavity with the same field decay rate $\kappa$ and resonance frequency $\omega_0$, setting $\varepsilon=g=0$. A certain class of photon scattering records obtained from this decay have been shown to model the continuous evolution of the cavity state during a downward switch~\cite{JumpsBist} for a time period of the same order as $\Delta t_{\rm loc}$. In particular, a spontaneous emergence of the unstable state in a trajectory of JC quantum bistability, leads to a conditioned state superposition, say at $t=0$, which is taken as the initial state of the empty cavity mode~\cite{Oprec}. It has the form $|\overline{\psi}_{\rm REC}(0)\rangle= c_1 |\alpha_1 \rangle + c_2 |\alpha_2\rangle$, with $|c_1|^2 \gg |c_2|^2$ and $|c_1|^2 + |c_2|^2=1$. 

A negligible overlap $|\langle \alpha_1|\alpha_2 \rangle|^2=\exp(-|\alpha_1-\alpha_2|^2) \ll 1$ suppresses cross-terms alongside the relative-phase effect between the two components. This means that all subsequent results pertaining to the two state amplitudes will depend only on their radii $|\alpha_1|$ and $|\alpha_2|$ in phase space. The un-normalized conditioned state (denoted by $|\overline{\psi}\rangle$) at time $t\sim \Delta t_{\rm loc}$ reads~\cite{Carmichael2013Ch4}
\begin{equation}\label{eq:psirec}
|\overline{\psi}_{\rm REC}(t)\rangle=\sum_{i=1,2} c_i (\sqrt{2\kappa} \alpha_i e^{-\kappa t_n})\ldots (\sqrt{2\kappa} \alpha_i e^{-\kappa t_1})\exp \left[-\tfrac{1}{2}|\alpha_i|^2 (1-e^{-2\kappa t})\right]\,|\alpha_i e^{-\kappa t}\rangle,
\end{equation}
where $n$ photoelectric emission ``clicks'' are recorded at times $t_1, t_2,\ldots t_n$. The form the above record wavefunction reveals a dynamical competition~\cite{CarmichaelSG1994} between a continuous evolution, expressed by the factors $\exp \left[-\tfrac{1}{2}|\alpha_i|^2 (1-e^{-2\kappa t})\right]$ which favor the lowest of $|\alpha_i|$'s, and the occurrence of jumps (discontinuities) linked to the factors $(\sqrt{2\kappa} \alpha_i e^{-\kappa t_n})$ favoring the largest of $|\alpha_i|$'s. Such competition plays out in each realization unraveling the ME~\eqref{eq:MEJC} with $\varepsilon=g=0$, when the cavity mode is initialized in $|\overline{\psi}_{\rm REC}(0)\rangle$. When the continuous evolution prevails uninterrupted by jumps, the trajectory models a downward switch with minimum duration. 

The so-called {\it null measurement record}, one where no photoelectron ``clicks'' are registered, is given by Eq.~\eqref{eq:psirec} with $n=0$. The relative weight $w(t)$ of the two components in the record probability density $\langle \overline{\psi}_{\rm REC}(t)|\overline{\psi}_{\rm REC}(t)\rangle$ corresponding to the decay of the superposition (where $w(0)=|c_1|^2/|c_2|^2$), reads 
\begin{equation}
\frac{w(t)}{w(0)}=\frac{\exp[-|\alpha_1|^2(1-e^{-2\kappa t})]}{\exp[-|\alpha_2|^2(1-e^{-2\kappa t})]} \approx e^{-2\kappa (|\alpha_1|^2-|\alpha_2|^2) t}.
\end{equation}
Setting $w(\Delta t_{\rm loc}/2)=1$ to produce the equal-weight superposition, assumed for the derivation of Eq.~\eqref{eq:Dtloc} in Ref.~\cite{JumpsBist}, provides a quantitative estimate for the relative weight $w(0)$. Owing to the normalization of the record state, we find to leading order:
\begin{equation}\label{eq:c12}
|c_2|^2 \approx \frac{|c_2|^2}{|c_1|^2}=e^{\kappa \Delta t_{\rm loc}}\,\frac{|{\alpha}_2^{\prime}|}{|{\alpha}_1^{\prime}|^2-|{\alpha}_2^{\prime}|(|{\alpha}_2^{\prime}|-1)}, \quad \text{and} \quad |c_1|^2=1-|c_2|^2.
\end{equation}
In the above expression, as in Eq.~\eqref{eq:Dtloc}, ${\alpha}_1^{\prime}$ and ${\alpha}_2^{\prime}$ are the conditioned bright and unstable-state amplitudes, respectively, midway through the switch. 

Having obtained the coefficients as deterministic functions of two coherent-state amplitudes, we can now calculate the probability of the null measurement record for times $t\gtrsim \Delta t_{\rm loc}$ as
\begin{equation}\label{eq:p0}
p_0(t)=\langle \overline{\psi}_{\rm REC}(t) |\overline{\psi}_{\rm REC}(t)\rangle_{n=0} = |c_1|^2 \exp[-|\alpha_1|^2(1-e^{-2\kappa t})] + |c_2|^2\exp[-|\alpha_2|^2(1-e^{-2\kappa t})].
\end{equation}
This quantity is central in determining the bright-state lifetime, signifying the end of coherent localization to the unstable state, with conditioned photon number $|\alpha_2|^2 \ll |\alpha_1|^2$. The unstable state subsequently decays to the vacuum ({\it i.e.}, the dim metastable state) over roughly an average cavity photon lifetime $(2\kappa)^{-1}$. The value of $p_0(t) \ll 1$ proves very sensitive to the exact cutoff time $t\equiv \tau$ in the duration of which no photons are to be emitted during the JC bistability switch as part of the empty-cavity null measurement record. A natural choice for the cutoff is $\tau=\Delta t_{\rm loc}+ (2\kappa |\alpha_2|^2)^{-1}$, the last term being the time waited for the loss from the cavity of the very first photon once coherent localization concludes at the unstable state. Monte Carlo simulations for the regime of operation selected here place this estimate at $\tau\approx \frac{3}{2}\Delta t_{\rm loc}$ which for $n_{\rm scale} \to \infty$ is a very small fraction of $\kappa^{-1}$.    

Knowing the null measurement record cavity state as a continuous and deterministic function, we may also calculate the conditioned output cavity photon flux $2\kappa \langle a^{\dagger} a (t) \rangle_{\rm REC}$ during a downward switch. The required photon number trajectory (using the normalized $|\psi_{\rm REC}(t)\rangle_{n=0}$) reads:
\begin{equation}\label{eq:n1}
\langle a^{\dagger} a (t) \rangle_{\rm REC}(t) \equiv \langle \psi_{\rm REC}(t) |a^{\dagger}a| \psi_{\rm REC} (t)\rangle_{n=0}=\frac{\sum_{i=1,2}|c_i|^2|\alpha_i|^2 e^{-2\kappa t} \exp[-|\alpha_i|^2(1-e^{-2\kappa t})]}{\sum_{i=1,2}|c_i|^2 \exp[-|\alpha_i|^2(1-e^{-2\kappa t})]}, \quad 0 \leq t \leq \Delta t_{\rm loc}.
\end{equation}
The above expression is in very good agreement with the formula derived in Ref.~\cite{JumpsBist} assuming an equal-weight superposition midway through the switch,
\begin{equation}\label{eq:n2}
\langle a^{\dagger} a (t^{\prime}) \rangle_{\rm REC}=\begin{cases}
\displaystyle \frac{\sum_{i=1,2}|\alpha_i^{\prime}|^2 e^{-2\kappa t^{\prime}} \exp[-|\alpha_i^{\prime}|^2(1-e^{-2\kappa t^{\prime}})]}{\sum_{i=1,2}  \exp[-|\alpha_i^{\prime}|^2(1-e^{-2\kappa t^{\prime}})]}\equiv f(t^{\prime}), \quad 0 \leq t^{\prime} \leq \Delta t_{\rm loc}/2, \\
(|\alpha_1^{\prime}|^2 + |\alpha_2^{\prime}|^2)-f(|t^{\prime}|), \quad -\Delta t_{\rm loc}/2 \leq t^{\prime} \leq 0.
\end{cases}
\end{equation}
This expression has by construction an inversion symmetry about $\tfrac{1}{2}(|\alpha_1^{\prime}|^2 + |\alpha_2^{\prime}|^2)$---the conditioned cavity photon number at an equal-weight superposition between the bright ($\alpha_1^{\prime}$) and unstable ($\alpha_2^{\prime}$) states --- at the displaced origin $t^{\prime}=0$. The coherent-state amplitudes in Eqs.~\eqref{eq:n1} and~\eqref{eq:n2} are related via $\alpha_{1,2}=\alpha_{1,2}^{\prime} \exp(\kappa \Delta t_{\rm loc}/2)$, as we can see from the decaying state amplitudes in Eq.~\eqref{eq:psirec}.
\begin{figure*}
\includegraphics[width=0.99\textwidth]{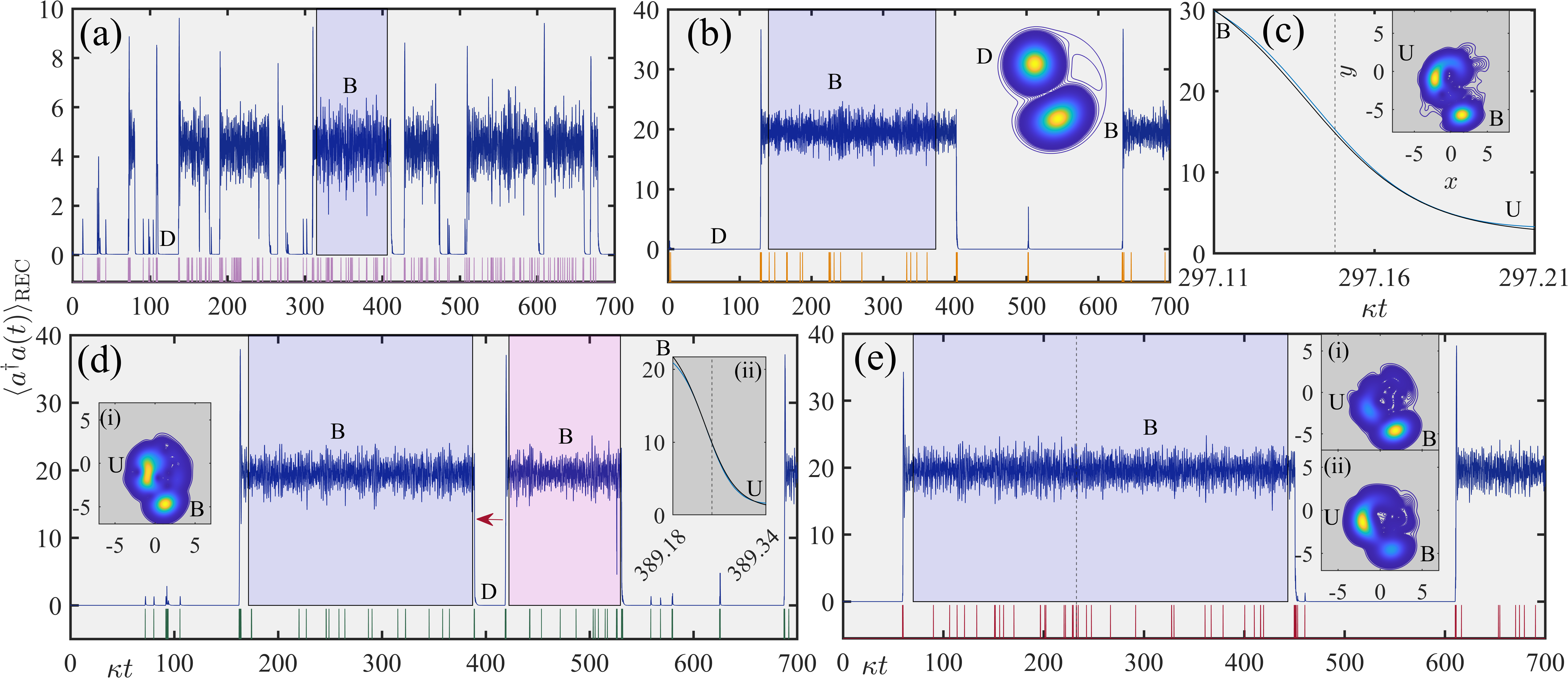}
\caption{{\it Bimodality on the boundary of a first-order dissipative quantum phase transition.} Sample quantum trajectories (blue lines) of the conditioned photon number $\langle a^{\dagger}a(t) \rangle_{\rm REC}$ against $700$ cavity lifetimes in (a ,b, d, e) and $0.1$ of a cavity lifetime in (c). The series of strokes in (a ,b, d, e) denotes the upward jumps. Operating conditions are: $g/\kappa=25$, $\varepsilon/\kappa=5.3$ in {\bf (a)}, $g/\kappa=50$, $\varepsilon/\kappa=11.5$ in {\bf (b)}, {\bf (d)}, {\bf (e)} and $g/\kappa=60$, $\varepsilon/\kappa=13.7$ in {\bf (c)}. The black line in (c) plots the null measurement photon number from Eq.~\eqref{eq:n1} with the bright and unstable conditioned state peaks identified at $\alpha_1^{\prime}=1.55-5.4i$ and $\alpha_2^{\prime}=-1.47-0.7i$, respectively. In all frames $\Delta\omega/\kappa=-8$. The inset in (b) depicts an unlabeled contour plot of the corresponding steady-state cavity distribution $Q_{\rm ss}(x+iy)$. The inset in (c) depicts the conditioned cavity distribution $Q(x+iy;t_1)$ at $\kappa t_1=297.145$, indicated by the broken line. Inset (i) in (d) depicts  the conditioned distribution $Q(x+iy;t_2)$ at $\kappa t_2= 389.244$ during the downward switch indicated by the red arrow. Inset (ii) compares the bistable trajectory (blue line) with the null measurement photon number from Eq.~\eqref{eq:n1} (black line) during $0.16$ of a cavity lifetime. The bright and unstable conditioned state peaks identified at $\alpha_1^{\prime}=1.1-4.36i$ and $\alpha_2^{\prime}=-0.3-i$, respectively. Insets (i) and (ii) in (e) plot $Q(x+iy;t_3)$ and $Q(x+iy;t_4)$ at $\kappa t_3= 232.594$ (indicated by the broken line) and $\kappa t_4=450.571$ (during the single downward switch in the trajectory), respectively. The conditioned-state amplitudes in (i) are $\alpha_1^{\prime}=1.75-4.6i$ and $\alpha_2^{\prime}=-1.4-2.15i$, while in (ii) we identify $\alpha_1^{\prime}=1.35-4.65i$ and $\alpha_2^{\prime}=-2.1-1.45i$.  The shaded rectangles in (a, b, d, e) indicate the part of each bright state selected for extracting the ratio $r$ of upward jumps to the total photoemissions. Letters B, U, D denote the bright, unstable and dim states, respectively.}
\label{fig:FIG2}
\end{figure*}

Having discussed the mapping of a downward switch to the decoherence in a damped empty cavity, we are in position to reinstate $\varepsilon$ and $g$ to deal with the unraveling of the full JC ME~\eqref{eq:MEJC}. In the trajectories of Fig.~\ref{fig:FIG2}, the peak times of the B1 parts and the coherent-localization intervals (B3 parts) are of the same order of magnitude; in other words $\Delta t_{\rm loc}\, \Delta \omega \sim 1$. As for the B2 parts, their unconditional excitation is given with very good accuracy by the steady-state solution of the ME~\eqref{eq:MEJC}. Indeed, the {\it quasi}probability distribution $Q_{\rm ss}(x+iy)$ plotted in the inset of Fig.~\ref{fig:FIG2}(b) identifies an equal-weight superposition of the B and D states, with the bright-state peak located in phase space at $|\alpha_1|=(x_1^2 + y_1^2)^{1/2}=4.439 \approx \frac{\sqrt{2}}{2}(g/\Delta\omega)$. The dim (D) state in $Q_{\rm ss}$ is practically the vacuum, which is also confirmed by individual trajectories ($\alpha_3 \approx 0$).

\section{Upward jumps as `critical' rare events: towards a Poisson limit}
\label{sec:Poisson}

As we have already seen in Fig.~\ref{fig:FIG1}, the ongoing evolution of the bright state in the course of an individual realization is associated with a scarcity of upward jumps (as opposed to the abundance of downward jumps). Upward jumps play the role of `critical' independent rare events {\it a posteriori} correlated with the spontaneous appearance of the unstable state. This is shown by conditioned $Q$ functions similar to the one depicted in inset (i) of Fig.~\ref{fig:FIG2}(e), registered a tiny fraction of $\kappa^{-1}$ before the time of an upward jump. From individual trajectories we also find that these events are unevenly distributed over part B2 of the bright-state (see Sec.~\ref{sec:const}) with an appreciable distance between them exceeding $\Delta t_{\rm loc}$ as defined in Sec.~\ref{sec:PSc}~\footnote{Bundled events separated by less than $\Delta t_{\rm loc}$ are still treated as independent, with $\alpha_{1, 2}$ conditioned on the specific upward jump. We are then dealing an alternative simplified viewing of records with nonzero values of $n$ in Eq.~\eqref{eq:psirec}, one where each photon emission is associated with the start of a new null measurement record with its own $p_0$. Strictly speaking, we cannot in that case speak of ``independent trials'' since the emissions in question are incorporated into a single record obtained from the decay of the same initial coherent-state superposition (see Refs.~\cite{Oprec, Carmichael2013Ch4}). 

Accepting this simplification obviates the need of considering the probabilities of records involving $n\geq 1$ photon emissions within $t\sim \Delta t_{\rm loc}$. Otherwise, the treatment becomes considerably complicated as it involves averaging over the random times $t_1, t_2,\ldots$ of certain photon emissions, which also leads to a less well defined cutoff in ascertaining a downward switch.}. Of particular operational significance is therefore the ratio $r$ of these events to the total number of photoelectron ``clicks'' in part B2 of the bright state, which is itself a stochastic quantity read {\it a posteriori} and varying with each bright-state appearance. The said ratio can be interpreted as an operational and conditional `nucleation rate'~\cite{Stats1, Stats2, Tretiakov2003, Rodin2005, Goldman1987} visualized in the phase-space representation, at which a nucleus (the unstable state) is formed with a very small probability amplitude $|c_2|^2 \ll 1$ lasting for a very short time $\sim \Delta t_{\rm loc} \ll \kappa^{-1}$, in anticipation of a macroscopic transition with a conditioned probability $p_0$.   

Looking back at the end of Sec.~\ref{sec:model}, we reinstate the simplifying assumption that the bright state amplitude $\alpha_1$ remains the same for all realizations, and coinciding with the corresponding peak of $Q_{\rm ss}(x+iy)$ [as determined by the ME~\eqref{eq:MEJC}] or, equivalently, with $(\overline{n(t)})^{1/2}$ in any occurrence of the bright state (extracted from its B2 part). The unstable-state amplitude $\alpha_2$, however, is assumed to remain constant only along a single specific occurrence (B2 part), but may vary from one bright state to the other within the same trajectory (later on we will relax this constraint). During the bright-state fluctuating evolution, the unstable state appears ``instantly'', i.e. in a short time compared to the `effective step' $\Delta t_{\rm loc}$ and, consequently, the cavity lifetime $\kappa^{-1}$. Therefore, the transition probability to the superposition $|\psi_{\rm REC}(0)\rangle = c_1 |\alpha_1 \rangle + c_2 |\alpha_2\rangle$ considered in Sec.~\ref{sec:PSc}, is $|\langle \alpha_1| \psi_{\rm REC}(0)\rangle|^2 \approx |c_1|^2$ (see Ref.~\cite{QM3}), given by Eq.~\eqref{eq:c12}. The weight $|c_1|^2$ must then multiply the null-record probability $p_0$ of Eq.~\eqref{eq:p0} to determine the likelihood of a downward switch. Following its appearance, according to our discussion in Sec.~\ref{sec:PSc}, the unstable state remains tractable in phase space for a time interval of the order of $\Delta t_{\rm loc}$ and, given that a downward jump has not yet materialized, vanishes until the next spontaneous creation of another conditioned $|\overline{\psi}_{\rm REC}(0)\rangle$ (the time origin is reset at each creation).  

Monte Carlo simulations of Eqs.~\eqref{eq:MC1}--\eqref{eq:MC3} indicate that the minimum value of the ratio $r$ is found to scale inversely proportional to $|\alpha_1|^4$. Despite the pronounced difference in the scaling of quantum fluctuations, a loose analogy can be intuitively drawn with the laser (subject to a weak-coupling limit, one where the corresponding scale parameter decreases with a growing dipole coupling strength). In the laser output, the deviation from an intensity correlation function of unity, owing to phase noise, is $\propto (\langle a^{\dagger}a\rangle_{\rm thr}/\langle a^{\dagger}a\rangle)^2$, where $\langle a^{\dagger}a\rangle_{\rm thr}$ is the photon number at threshold and $\langle a^{\dagger}a\rangle$ is the photon number above threshold (see Sec. 8.3.3 of Ref.~\cite{CarmichaelBook1}). We regard the distribution of the rare events interspersed in the bright-state fluctuating evolution as statistically akin to that of the photon counts responsible for the deviation from a coherent-state output in a laser operating above threshold (expressed by the Schawlow--Townes linewidth) --- abiding by  the operational meaning of the intensity correlation~\cite{BrownHTwissI, BrownHTwissII, Brown1956, Glauber1963Coh, Hamsen2017}. This conjecture is supported by the form of the Fokker--Planck equation for the field amplitude fluctuations, whose diffusion term (in optical frequencies, and at sufficiently low temperatures in microwave frequencies) scales primarily with the number of photons in the laser mode due to spontaneous emission well below threshold~\cite{CarmichaelBook1}. Taking $\langle a^{\dagger}a\rangle_{\rm thr} \sim 1$ (since a single photon excitation is essentially the ``threshold'' for triggering the cascade of upward jumps along the JC excitation spiral in the B1 part), the ratio of the ``spontaneous'' appearances of the unstable state over the background of a high output photon flux ``above threshold'', is of the order of $r_{\rm min}=1/\langle a^{\dagger}a\rangle^2 \approx 1/|\alpha_1|^4$. The analogy is expected to fail in what concerns the operational consequences of the two kinds of events under comparison, closely tied to the different role of quantum fluctuations in the two systems: while in the laser the phase noise continuously diffuses the field distribution in the complex plane $x_t + i y_t$ in the course of very many (typically $\sim 10^6$) cavity lifetimes~\cite{CarmichaelNoh}, the ``spontaneous'' appearances of the unstable state in the JC quantum trajectories of amplitude bistability carry with them the possibility of an abrupt ({\it i.e.}, taking place within a small fraction of a cavity lifetime) macroscopic switch [with the probability $p_s$ of Eq.~\eqref{eq:ps} below], in accordance with the notion of a first-order phase transition; the measure of such `discontinuity' is provided by the actual value of $\Delta t_{\rm loc}$. 

As we mentioned, the above estimate is also verified by the simulated photon scattering records. For instance, part B2 of the bright state depicted in Fig.~\ref{fig:FIG2}(a) has $\overline{n_1(t)}=4.4$ and indeed the ratio of upward jumps over the total number of cavity emissions is leveling with its minimum value $r=1/4.4^2 \approx 0.052$. Likewise, in the photon-number trajectory of Fig.~\ref{fig:FIG2}(b), the upward jump ratio in the selected part B2 is $r=0.0026$, equal to $r_{\rm min}=[1/\overline{n_1(t)}]^2=(1/19.53)^2=0.0026$ (with $\overline{n_1(t)}$ practically coinciding with the peak radius of $Q_{\rm ss}$ corresponding to the bright state, as depicted in the inset). This ratio, when operating at $(g_b,\Delta\omega,\varepsilon_b)$, dropped by an order of magnitude with respect to that of frame (a) [the set $(g_a,\Delta\omega,\varepsilon_a)$], as indicated by the order of magnitude of the factor $(g_b/g_a)^4=2^4=16$ (see Sec.~\ref{sec:const}). 

Let us at this point bring the unstable state into the picture of bistable switching, starting with the coherent localization instance depicted in Fig.~\ref{fig:FIG2}(c). In very good agreement with the predictions of Eq.~\eqref{eq:n1}, we find that the downward switch is concluded within $\kappa \Delta t_{\rm loc}=0.102$ [exactly matching the prediction of Eq.~\eqref{eq:Dtloc}], and the cavity state is given by a coherent-state superposition with equal weights midway through the switch (the mismatch from the exact value $\kappa \Delta t_{\rm loc}/2$ is due to the deviation of the two B and U distributions from a coherent-state profile primarily due to the intense fluctuations of the unstable state and secondarily due to squeezing of quantum fluctuations in the bright state~\cite{CarmichaelBook2}). The same is true for the downward switch in inset (ii) of Fig.~\ref{fig:FIG2}(d), completed within a somewhat longer $\kappa \Delta t_{\rm loc}=0.160$, once again in agreement with Eq.~\eqref{eq:Dtloc} which predicts $\kappa \Delta t_{\rm loc}=0.155$. The absence of photon emissions in the trajectory is indeed verified up to $t=\tau=\frac{3}{2}\Delta t_{\rm loc}$, the cutoff time taken for Eq.~\eqref{eq:p0}.   

From the example set by Fig.~\ref{fig:FIG1}(b), we find that, for a given ratio $r$, the total number of upward jumps in the duration $\kappa T$ of the bright state is $N=r (2\kappa |\alpha_1|^2) T$, where $2\kappa |\alpha_1|^2$ is total output photon flux and $T$ is the lifetime of the metastable state. On the other hand, as we argued above, the ``success probability'' in each of the $N \gg 1$ ``independent trials'' is given by the product
\begin{equation}\label{eq:ps}
p_s=p_0(|\alpha_1|, |\alpha_2|;\tau) \, |c_1|^2,
\end{equation}
with $p_s \ll 1$ and $N p_s \sim 1$. Therefore, the downward-switch probability $P$ is that of a single ``success'' for a random variable subject to the binomial distribution, namely
\begin{equation}
P=\binom{N}{1} p_s (1-p_s)^N.
\end{equation} 
From the Poisson limit theorem, this probability is approximated by
\begin{equation}\label{eq:PG}
\boxed{P(x) = x e^{-x}, \quad \text{with} \quad x=N p_s.}
\end{equation} 
The latter can be regarded as a probability density function of a Gamma(2,1) distribution (with shape parameter $2$ and rate parameter $1$) against the continuous random variable $x=N p_0(|\alpha_1|, |\alpha_2|;\tau) \, |c_1|^2$, which determines the likelihood of a particular lifetime through $N=r 2\kappa |\alpha_1|^2 T$. The distribution is asymmetric: it peaks at $x_{\rm max}=1$ and has mean $\overline{x}=2$, with most values concentrated about the peak and few outcomes stretching out to the exponential tail.   

\begin{figure*}
\includegraphics[width=0.7\textwidth]{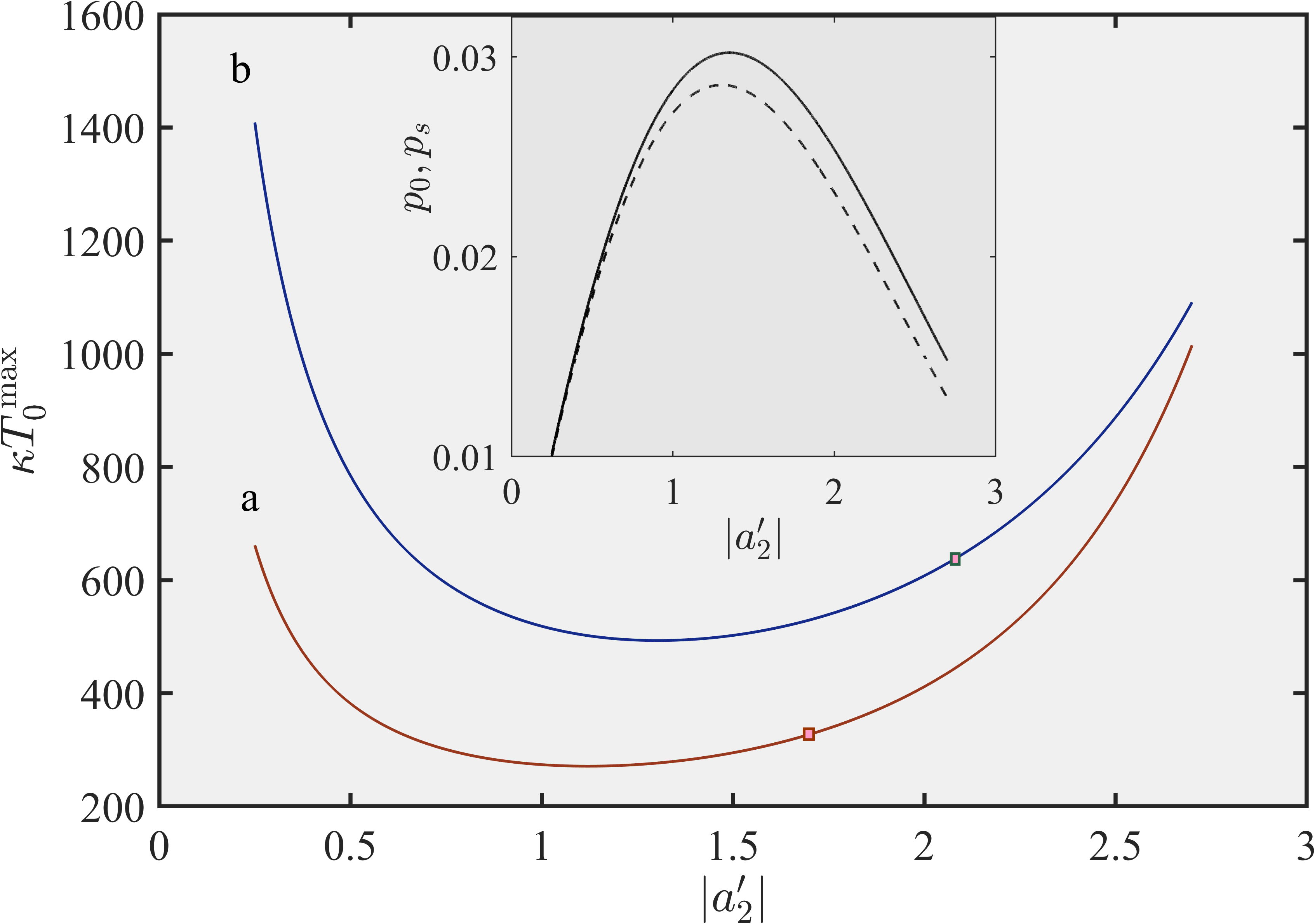}
\caption{{\it Bright-state lifetimes for increasing $n_{\rm scale}$.} Dimensionless maximum most probable lifetimes from Eq.~\eqref{eq:T0} as a function of the unstable-state amplitude $|\alpha_2^{\prime}|$ for fixed $|\alpha_1^{\prime}|^2=19.70$ and $28.21$ in curves {\bf a} and {\bf b}, respectively. These values correspond to the bright-state peaks of $Q_{\rm ss}(x+iy)$ for the operating parameters used to generate the bistable trajectories in frames (b) with $n_{\rm scale}=600$, and (c) with $n_{\rm scale}=900$, respectively, of Fig.~\ref{fig:FIG2}. The inset plots $p_0(|\alpha_1^{\prime}|,|\alpha_2^{\prime}|;\tau)$ from Eq.~\eqref{eq:p0} (solid line) and $p_s=|c_1|^2 p_0$ using also Eq.~\eqref{eq:c12} (broken line), evaluated at $\tau=\tfrac{3}{2}\Delta t_{\rm loc}$, corresponding to the main curve {\bf b}. The two square points in each curve mark the corresponding unconditional {\it a priori} estimates with $|\alpha_2^{\prime}|=|\tilde{\alpha}_2|$ (see Sec.~\ref{sec:conclusions}).  As mentioned in the text, $\alpha_{1,2}=\alpha_{1,2}^{\prime} \exp(\kappa \Delta t_{\rm loc}/2)$.}
\label{fig:FIG3}
\end{figure*}

Therefore, we may assert that the most probable lifetime of the metastable state can be estimated as 
\begin{equation}\label{eq:T0}
T_0= \left(2\kappa r |\alpha_1|^2 p_0(|\alpha_1|, |\alpha_2|;\tau) |c_1|^2 \right)^{-1}.
\end{equation} 
The above expression attains its maximum value at $r_{\rm min}=1/|\alpha_1|^4$, equal to
\begin{equation}\label{eq:T0m}
\boxed{T_0^{\rm max}=\frac{|\alpha_1|^2}{2\kappa p_0(|\alpha_1|, |\alpha_2|;\tau) |c_1|^2},}
\end{equation}
where $p_0(|\alpha_1|, |\alpha_2|;\tau)$ and $|c_1|^2$ are given by Eqs.~\eqref{eq:p0} and~\eqref{eq:c12}, respectively. Equation~\eqref{eq:T0}, as derived from the general distribution~\eqref{eq:PG}, forms the central result of this report. Figure~\ref{fig:FIG3} depicts $T_0^{\rm max}$ against the unstable-state amplitude halfway through the switch and a constant value of the bright state amplitude corresponding to the values $n_{\rm scale}=625$ and $900$ (see Fig.~\ref{fig:FIG2}) in curves labeled {\bf a} and {\bf b}; for the latter, $p_0(|\alpha_1|, |\alpha_2|;\tau)$ is also plotted from Eq.~\eqref{eq:p0} against $|\alpha_2^{\prime}|$. We observe the presence of a `plateau' about $|\alpha_2^{\prime}|\approx 1$, shifting to the right with increasing $n_{\rm scale}$, together with the overall growth of lifetimes. A qualitatively similar increase of the bright-state lifetimes against the scaled drive amplitude is depicted in Fig. 6(a) of~\cite{Vukics2019}.

The shape of $\kappa T_0^{\rm max}$ is predominantly influenced by the functional dependence of $p_0$ on the two conditional cavity amplitudes, with an opposite monotonicity and a sharper peak at $|\alpha_2^{\prime}|\approx 1$. We remark that owing to the same weights of the dim and bright states in the steady-state solution of ME~\eqref{eq:MEJC} on the boundary of a first-order QPT, and the ergodicity of quantum trajectories~\cite{Cresser2001}, the same functional dependence is also expected to govern the maximum average stochastic lifetimes of the dim state. In that sense, the average lifetime of the dim state on the said boundary is implicitly determined by a highly nonlinear function of the cavity excitation in the bright state~\footnote{There is a slight mismatch between the values of the scaled drive amplitude $\varepsilon/g$ for which the peaks of the B and D states in $Q_{\rm ss}(x+iy)$ attain equal heights (which we use for simplicity in this report), and those for which these two metastable states have equal average lifetimes---a criterion used in Ref.~\cite{Vukics2019} to define the boundary of the first-order QPT. The mismatch (owing to the JC nonlinearity) reveals once again the importance of operationally defining the said boundary.}. 

Armed with these observations, let us now return to the bistable switching trajectories of Fig.~\ref{fig:FIG2}. From the trajectory shown in frame (d), we can identify the involvement of an unstable state with $|\alpha_2^{\prime}|\approx 1$. Consulting curve {\bf a} of Fig.~\ref{fig:FIG3}, we find that the corresponding most probable maximum cavity lifetime is $\kappa T_0^{\rm max}\approx 270$ cavity lifetimes. This is in very good agreement with the bright-state lifetime in the trajectory of Fig.~\ref{fig:FIG2}(b), where in the corresponding B2 part we identify an $r=r_{\rm min}=0.0026$ for which Fig.~\ref{fig:FIG3} is produced. What are we then to expect when $r > r_{\rm min}$? 

From Eq.~\eqref{eq:T0}, we infer that for two different bright state occurrences and with upward jump ratios $r_{\rm min}$ and $r$, their corresponding lifetimes are likely to conform to the proportionality law $T/T^{\rm max}_0=r_{\rm min}/r$. Let us look again into Fig.~\ref{fig:FIG2}(d). The upward-jump ratio in the B2 shaded part is $r=0.0038$. Based on the said proportionality relationship with reference to $r_{\rm min}=0.0026$, the most probable lifetime of such state is then $\kappa T=(26/38)\,270\approx 185$ cavity lifetimes, which is in reasonable agreement with the actual $220$ cavity lifetimes on the record. The immediately next reappearance of the bright state (pink rectangle to the right of the arrow) has $r=0.0078$ and the predicted $\kappa T=(26/78)\,270\approx 90$ is again in good agreement with the actual $100$ lifetimes registered.  The trajectory of Fig.~\ref{fig:FIG2}(e) evinces more than one unstable-state amplitudes forming coherent-state superpositions. In the two instances selected, however, both have amplitudes with very similar radii in phase space, equal to $|\alpha_2^{\prime}|\approx 2.55$. With $r=0.005$ in the shaded B2 part, and with reference to curve {\bf a} of Fig.~\ref{fig:FIG3}, we estimate a $\kappa T=(26/50)\,800\approx 416$, which is once more in good agreement with the $390$ lifetimes on the record. Of course, not much should be expected from the proportionality law, which is limited in its own right. For it assumes that all lifetimes under consideration have $x=x_{\rm max}=1$ [as does Eq.~\eqref{eq:T0}], while they may well correspond to different values of $x$ with their own probability density $P(x)$ along the Gamma distribution.      

The last instance testifying to the presence of more than one unstable states warrants a further qualification. So far, we have placed the bright and unstable states on an equal footing, treating them both as coherent states with amplitudes $\alpha_1$ and $\alpha_2$, respectively. In fact, as we have seen, the unstable state has a much shorter lifetime $\sim \Delta t_{\rm loc}$ in comparison to that of the bright $\sim T^{\rm max}_0$. More importantly, being a rare-event formation with intense fluctuations, the unstable state does not have a fixed peak position throughout its several appearances in the bright state; there are also instances where the cavity $Q$ functions evince two or more coexisting peaks. We have already met with an example of the fluctuations of the unstable state during $\Delta t_{\rm loc}$ in the insets of Figs.~\ref{fig:FIG2}(c, d). These fluctuations are responsible for the deviation of the midway position in the coherent localization along photon-number trajectories, from the time instant when an equal-weight superposition of B and U is conditioned.  

It would then seem more appropriate to account for a collection of ``success probabilities'' corresponding to each occurrence of the unstable state, with peaks of different radii in phase space (while still assuming the constancy of $\alpha_1$ throughout the realizations). Figure~\ref{fig:FIG2}(e) provided a special example where both the unstable peaks shown were resolved with the same radius $|\alpha_2^{\prime}|$. To account for a more general case, we consider two recurring amplitude peaks in the lifespan of the bright state, say $\alpha_{2,u}$ and $\alpha_{2,l}$ (with $|\alpha_{2,u}| > |\alpha_{2,l}|$). We can then write for the total number of rare events during $T$ (we omit the argument $|\alpha_1|$ for brevity): 
\begin{equation}
N=N_{u}+N_{l}=r_u\,2\kappa |\alpha_{1}|^2 T + r_l\,2\kappa |\alpha_{1}|^2 T, 
\end{equation}   
with $r_u$ and $r_l$ the corresponding upward jump to total emission ratios. The coherent-localization probabilities $p_0$ and coefficients $|c_1|^2$ are given by Eqs.~\eqref{eq:T0},~\eqref{eq:c12}, evaluated with the same $\alpha_1$ (assumed so for simplicity) and the two different amplitudes $\alpha_{2(u,l)}$. With $p_0(|\alpha_{2(u,l)}|;\tau) \ll 1$, the corresponding Poisson binomial distribution can be approximated by a Poisson distribution with mean
\begin{equation}
\begin{aligned}
x&=N_{u}p_0(|\alpha_{2,u}|;\tau) + N_{l}p_0(|\alpha_{2,l}|;\tau) \\
& =r_u\,2\kappa |\alpha_{1}|^2 T p_0(|\alpha_{2,u}|;\tau) |c_1|^2(|\alpha_{2,u}|) + r_l\,2\kappa |\alpha_{1}|^2 T p_0(|\alpha_{2,l}|;\tau) |c_1|^2(|\alpha_{2,l}|).
\end{aligned}
\end{equation}
Setting $x=x_{\rm max}=1$ to reach the peak of the corresponding Gamma distribution yields again the most probable lifetime
\begin{equation}
T=[r_u\,2\kappa |\alpha_{1}|^2 p_0(|\alpha_{2,u}|;\tau) |c_1|^2(|\alpha_{2,u}|) + r_l\,2\kappa |\alpha_{1}|^2 p_0(|\alpha_{2,l}|;\tau) |c_1|^2(|\alpha_{2,l}|)]^{-1}.
\end{equation} 
In full generality, we ought to consider a distribution of peaks over the independent rare events of the unstable-state occurrence, each associated (label $i$) with its own ``success probability'' $|c_{1i}|^2 p_{0i}(|\alpha_{2i}|;\tau)$, in what formally substantiates the Poisson binomial distribution~\footnote{In that spirit, record probabilities $\langle \overline{\psi}_{\rm REC}(t) |\overline{\psi}_{\rm REC}(t)\rangle$ from Eq.~\eqref{eq:psirec} with $n \geq 1$ photon emissions can be be taken into account, each one with an associated ``success probability''. As we mentioned in a previous footnote, these records will incorporate the bundled upward jumps (during a typical$~\Delta t_{\rm loc}$) resulting from the conditioned decay of a single $|\overline{\psi}_{\rm REC}(0)\rangle$.}.

\section{Concluding remarks}
\label{sec:conclusions}

In conclusion, we have detailed the mechanism responsible for determining the lifetime of highly-excited metastable states in JC bistability. Its predictions mark the departure from a single exponential behaviour in what makes the quantum analogue of the Arrhenius law~\cite{Hanggi1990} via a minimum-action method~\cite{Zakine2023, Xiang2026}, and bring into the frame the notion of macroscopic state stabilization of the strong-coupling limit. The latter signature of quantum coherence appears in the form of the short bound-pair correlation time $\Delta t_{\rm loc}$, which sets up the timescale associated with the rare events, as well as in the continuous and deterministic expression for the localization probability $p_0$ which enters the binomial distribution as the ``success probability'' on the independent occurrence of each such rare event. Therefore, a simple scaling relation --- exponential or power law in terms of $n_{\rm scale}$ --- is conceptually inadequate to account for the ``thermodynamic limit'' $n_{\rm scale}\to \infty$ in its operational manifestation; instead, both the above quantities--- $\Delta t_{\rm loc}$ and $p_0$ --- must be consistently taken into account as nonlinear functions of the cavity excitation. Moreover, we need to bear in mind that the lifetimes in question are actually governed by the general skewed probability distribution of Eq.~\eqref{eq:PG}, which means that few occasions of very long lifetimes on the exponential tail are noted in trajectories even when the ensemble-average results (such as the $Q_{\rm ss}$ function) indicate a negligible presence of the bright state---away from the boundary of the first-order dissipative QPT. The abovementioned distribution $P(x)$ is not constrained on that boundary, and in principle allows the calculation of all moments of $T$ in every possible appearance of amplitude bistability and for any appropriate set of operating parameters $(\Delta\omega/\kappa, \varepsilon/\kappa, g/\kappa)$.

In contrast to the bright state duration, however, only the first moment of the dim-state lifetimes can be inferred from the ergodicity of quantum trajectories and the relative weight of the dim and bright states in $Q_{\rm ss}$ (or a similar steady-state ensemble average) on the basis of $P(x)$. The difficulty to provide an equivalent general distribution to $P(x)$ for the bright state, can be traced back to the absence of `macroscopic' coherence (one that can be attributed to the localization of coherent states for the collective excitation) and an associated timescale (the like of $\Delta t_{\rm loc}$) in the occurrence of an upward switch --- a consequence of the breakdown of detailed balance in amplitude bistability~\cite{Reiner2001, Denisov2002, CarmichaelFosterChapter, JumpsBist}. Instead, in terms of the quantum-trajectory theory, it can be formulated as the record probability $\langle \overline{\psi}_{\rm REC}(t)|\overline{\psi}_{\rm REC}(t)\rangle$ where $|\overline{\psi}_{\rm REC}(t)\rangle$ is a conditioned state function starting from the vacuum (dim state) and comprising a cascade of at most $n_{\rm max}$ upward jumps [under the hierarchy~\eqref{eq:hsc}] interrupting Rabi oscillations of increasing frequency, in a timespan $\sim 1/\Delta \omega$. Hence, in absence of a coherent mechanism for state transfer, finding the upward-switch probability is tantamount to solving a photon counting problem wtihout a unifying intrinsic timescale like $\Delta t_{\rm loc}$. Phenomenologigally, the probability we wish to determine assumes the form of a fluctuation likelihood~\cite{Stats1} with reference to the bright-state excitation, as $\mathcal{P}(m) \propto \exp(m-|\alpha_1|^2)$. In this expression, $m$ is the number of photoelectron ``clicks'' corresponding to an ordered sequence of highly bunched upward jumps (with $1\leq m\leq |\alpha_1|^2 < n_{\rm max}$) registered during a set period $\sim 1/\Delta\omega$ initiated by the first upward-jump ``click'' in the vacuum (D state) background. 

In phase space, while the B and U states may be `stabilized' during a downward switch in the strong-coupling limit, a similar `stabilization' is certainly precluded for an upward switch; for the {\it single} squeezed excited-state distribution constantly changes position while tracking the JC excitation path, in a discontinuous manner conditioned on how a specific cascade of upward jumps pans out. Nevertheless, we may note that Rabi oscillations, responsible for a quantum beat pattern in the output intensity correlation at the few-photon JC resonances~\cite{Shamailov2010, Beat2022}, resolve a ``coherent barrier'' in imparting further excitation to the oscillator. Prolonged Rabi oscillations are likely to be interrupted by downward jumps due to the cavity decay, lowering the probability for realizing a cascade of upward jumps leading to the bright state. This barrier is formed by the very JC spectrum which is sharply defined in the strong-coupling limit~\cite{CarmichaelBook2}, and is to be overcome by the external drive in an ``incoherent'' fashion  through changing the frequency with which the conditioned photon emission probability oscillates, at different phases in each quantum beat cycle. The two competing trends --- the tendency to sustain multi-photon resonant oscillations as $n_{\rm scale} \to \infty$ {\it vs.} the requirement to condition the bright state on a cascade of upward jumps induced by the drive --- are evinced, for example, by the ``unsuccessful blink-on'' events noted in Ref.~\cite{Vukics2019}.

The upward jump ratio $r$ and the particular amplitude(s) $\alpha_2$ in each manifestation of the bright state are {\it a posteriori} read as the two principal stochastic variables controlling the state lifetime. In want of a single {\it a priori} coarse estimate for the maximum most likely duration we can assume that in all realizations, for a given set of $(g/\kappa, \varepsilon/\kappa, \Delta\omega/\kappa)$ on the boundary of a first-order QPT, there is a common upward-jump ratio $r=1/|\alpha_1|^4$, and all occurrences of the unstable state in the phase-space distributions are replaced by a single coherent state with an unconditional amplitude. Observing the hierarchy of scales defined in Eq.~\eqref{eq:hsc}, we can read Eqs.~\eqref{eq:PG} and~\eqref{eq:T0m} with $|\alpha_1|^2\approx|\alpha_1^{\prime}|^2=[g/(\sqrt{2}\Delta\omega)]^2 \gg 1$, while for $|\alpha_2|^2\approx |\alpha_2^{\prime}|^2 \sim 1$, we may adopt the neoclassical value $|\tilde{\alpha}_2|^2$ solving Eq.~\eqref{eq:neocl}, to obtain the most probable lifetime as a given function of only a single scaled variable~\footnote{This statement is true only when the hierarchy of scales~\eqref{eq:hsc} is observed. In fact, as we approach resonant driving with $(\Delta\omega/\kappa)^2 \sim 1$, the steady-state photon number on the boundary of the first-order QPT exceeds $n_{\rm scale}$ (see Figs. 1 and 2 of Ref.~\cite{Carmichael2015}, and in particular Fig. 2(c) therein). Hence, for the {\it a priori} estimate of the maximum average lifetime we should also resort to the neoclassical amplitude, setting $|\alpha_1|^2\approx|\alpha_1^{\prime}|^2=|\tilde{\alpha}_1|^2$ from Eq.~\eqref{eq:neocl}.} from the parameters entering the ME~\eqref{eq:MEJC}, namely the ratio $g/\Delta \omega$ ---  see the two points indicated in Fig.~\ref{fig:FIG3}. Thus, the departure from an Arrhenius-type, or a power-law, scaling can be quantified at the QPT boundary for a given $g/\kappa$ (or $n_{\rm scale}$). On that basis, the unconditional minimum switching rate $\lambda_{\rm min}$ [on the boundary of the first-order QPT and irrespective of the hierarchy~\eqref{eq:hsc}] can be deduced from the definition of the peak position $x_{\rm max}$ in the probability distribution $P(x)$, as the coefficient multiplying the lifetime $T_0^{\rm max}$: 
\begin{equation}\label{eq:rate}
\lambda_{\rm min}=r_{\rm min} 2\kappa |\tilde{\alpha}_1|^2 p_s=(2\kappa/|\tilde{\alpha}_1|^2)\,|c_1|^2\, p_0(|\tilde{\alpha}_1|, |\tilde{\alpha}_2|;\tau),
\end{equation}
where $|c_1|^2$ is also taken a function of the amplitudes $|\tilde{\alpha}_1|, |\tilde{\alpha}_2|$ satisfying Eq.~\eqref{eq:neocl}. Equation~\eqref{eq:rate} provides us with another {\it a priori} estimate which is once again a highly nonlinear function of the (neoclassical) cavity excitation. The unstable-state amplitude critically features as an independent variable, in contrast to what we would expect from a typical ensemble-average result. 

Our treatment of bistable switching retains its generality so long as a clear separation of timescales holds, distinguishing the lifetime of the unstable state --- resolved here by upward photon jumps as independent rare events --- and the time of a downward switch (here both $\sim \Delta t_{\rm loc}$), from the metastable-state lifetime; in the JC quantum amplitude bistability this separation is expressed by the inequality $\Delta t_{\rm loc} \ll \kappa^{-1} \ll T$. Spontaneous emission from the `atom' to modes of the radiation field other than the privileged cavity mode puts the separation into question, with $\Delta t_{\rm loc}$ approaching $\kappa^{-1}$, and eventually losing its operational significance when the two-state atom decays much faster than the cavity mode. In that extreme, corresponding, {\it e.g.}, to the average steady-state photon number plotted in Figs. 7 (c, d) of~\cite{Carmichael2015}, the downward switch is no longer modeled by a coherent-localization process. In conclusion, for the experimental setups where the above inequality holds, the particularity of a strong-coupling ``thermodynamic'' limit, taking $n_{\rm scale}=g^2/(4\kappa^2) \to \infty$, lies on the stabilization of the unstable state, as imprinted on the conditioned cavity distribution functions. This enables coherent localization between distinct coherent states during $\kappa \Delta t_{\rm loc} \to 0$, nonlinearly scaling with the cavity excitation, and demonstrates the prominent relevance of quantum trajectory theory through the null measurement record. 

The data and codes underlying this work are openly available on figshare at this \href{https://doi.org/10.17045/sthlmuni.35257984}{DOI}.

\bibliography{bibliography_bist_times}

\end{document}